\documentclass[
 aps,
 prl,
 amsmath,amssymb,
 reprint,
 superscriptaddress,
 longbibliography,
]{revtex4-2}

\usepackage{graphicx}
\usepackage{dcolumn}
\usepackage{bm}
\usepackage[mathlines]{lineno}

\usepackage{hyperref}
\usepackage{siunitx}
\DeclareSIUnit\bar{bar}
\usepackage{wasysym}

\newcommand{\SLAC}{SLAC National Accelerator Laboratory, Menlo Park, California 94025, USA}
\newcommand{\StanfordApplPhys}{Department of Applied Physics, Stanford University, Stanford, California 94305, USA}
\newcommand{\Sandia}{Sandia National Laboratories, Albuquerque, New Mexico 87123, USA}
\newcommand{\StanfordMech}{Department of Mechanical Engineering, Stanford University, Stanford, California 94305, USA}
\newcommand{\TelAviv}{The School of Physics and Astronomy, Tel Aviv University, Tel Aviv, 69978, Israel}
\newcommand{\TelAvivEng}{The School of Electrical Engineering, Tel Aviv University, Tel Aviv, 69978, Israel}
\newcommand{\StanfordPhysics}{Department of Physics, Stanford University, Stanford, California 94305, USA}

\begin{document}

\title{Role of temporal asymmetry in laser proton acceleration}

\author{G. D. Glenn}
\email{gdglenn@sandia.gov}
\affiliation{\SLAC}
\affiliation{\StanfordApplPhys}
\affiliation{\Sandia}
\author{G. Jain}
\affiliation{\SLAC}
\affiliation{\StanfordMech}
\author{T. Meir}
\affiliation{\TelAviv}
\affiliation{\TelAvivEng}
\author{A. Marret}
\affiliation{\SLAC}
\author{N. Popper}
\affiliation{\TelAviv}
\author{R. Halifa Levi}
\affiliation{\SLAC}
\affiliation{\TelAviv}
\author{T. Catabi}
\affiliation{\TelAviv}
\author{M. Elkind}
\affiliation{\TelAviv}
\author{J. Gama}
\affiliation{\SLAC}
\affiliation{\StanfordPhysics}
\author{A. Levanon}
\affiliation{\TelAviv}
\author{A. Levinson}
\affiliation{\TelAviv}
\author{S. H. Glenzer}
\email{glenzer@slac.stanford.edu}
\affiliation{\SLAC}
\affiliation{\StanfordMech}
\author{M. Gauthier}
\affiliation{\SLAC}
\author{I. Pomerantz}
\affiliation{\TelAviv}

\date{\today}

\begin{abstract}
Laser temporal pulse shaping has been empirically shown to improve the performance of laser-driven proton sources, but a comprehensive explanation of this effect has proved elusive. We show with experiments, numerical simulations, and analytic theory that post-pulses produced with third-order dispersion can establish a longer-lived accelerating sheath field and increase the maximum proton energy. Our theoretical results quantitatively predict and explain the experimental optimum, providing a path toward optimizing proton beams accelerated by the next generation of multipetawatt lasers.
\end{abstract}

\maketitle

Proton beams accelerated by short-pulse, high-intensity lasers attract significant interest due to their high fluxes, short pulse durations, and peak energies exceeding 100~MeV \cite{Snavely2000,Wilks2001,Macchi2013,Ziegler2024}. Over three decades of research, these sources have moved steadily closer to the requirements of applications ranging from cancer therapy to plasma physics to materials science \cite{Malka2004,Patel2003,Schaeffer2023,Barberio2018}. While the highest proton energies have been achieved with large petawatt-class lasers delivering tens or hundreds of joules per pulse, increasing the maximum proton energy that can be achieved with smaller laser systems has been a key area of study, leading to substantial innovations in target and laser technology \cite{Schwoerer2006,Zeil2010,Kaymak2019,Dover2023}. This is motivated by the fact that these systems typically operate at Hz-scale repetition rates or above, potentially enabling much higher total particle fluxes when operated over hundreds or thousands of pulses.

Access to laser-driven proton acceleration at high repetition rates enables detailed parametric studies of the acceleration process. One such research avenue is temporal shaping of the drive laser pulse, which has yielded improvements of up to ${\sim}37\%$ in the maximum proton energy \cite{Ziegler2021,Permogorov2022,Psikal2024,Varmazyar2025}. Pulse shaping can be performed by detuning the separation distance of the laser gratings or by using an acousto-optic programmable dispersive filter (AOPDF) to modify spectral phase components of the laser pulse such as the group delay dispersion ($D_{2}$) or third-order dispersion ($D_{3}$). In general, adding $D_{2}$ to a compressed laser pulse induces a spectral chirp and symmetrically lengthens the pulse duration, while $D_{3}$ produces asymmetry in the main pulse and induces pre- or post-pulses. However, an understanding of the role of temporal pulse shaping in proton acceleration is only now emerging, as most studies to date have been limited to empirical demonstrations \cite{Tayyab2018,Ziegler2021,Permogorov2022,Glenn2026}. 

Preliminary studies of the role of $D_{3}$ suggest that an asymmetric laser pulse shape incorporating post-pulses can improve ion cutoff energies by re-heating the electrons in the target and producing stronger accelerating fields \cite{Varmazyar2025}. To understand how this process occurs and predict the optimal laser pulse shape, we performed a parametric study of the role of $D_{3}$ in laser-driven ion acceleration.
By collecting the results of thousands of laser shots, we show in this work that laser post-pulses produced by $D_{3}$ improve proton acceleration performance via a longer-lived rear-side sheath field resulting from repeated heating of the target electrons. 
Importantly, we also find that our experimental $D_{3}$ optimum is quantitatively predicted by both 3D particle-in-cell (PIC) simulations and an analytical model. 

\begin{figure}
    \centering
    \includegraphics[width=\linewidth]{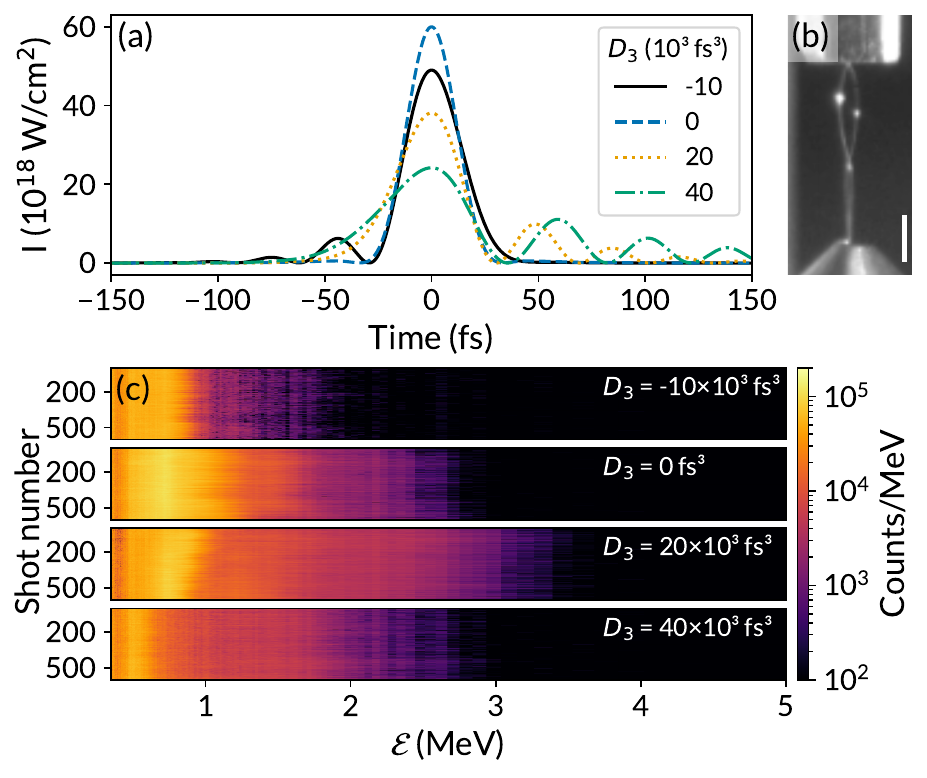}
    \caption{(a) Laser temporal profiles computed using different values of $D_{3}$. (b) The 380~nm thick liquid water sheet target during in-vacuum operation. The image was obtained using a CCD camera that continuously monitored the liquid target. The white scale bar at the lower right is 1~mm long. (c) Single-shot proton energy spectra from four different collections of 600 consecutive 10~Hz shots obtained using laser pulses with different values of $D_{3}$ were highly stable for each configuration.}
    \label{fig:setup}
\end{figure}

The experiment was performed using the NePTUN 20 TW Ti:Sa laser \cite{Porat2019}, which delivered 300~mJ pulses at a repetition rate of 10~Hz. The linearly polarized laser with a center wavelength $\lambda=0.8$~\unit{\micro\meter} was focused on the target at normal incidence to a peak intensity on target of $I=6\times10^{19}$~W/cm\textsuperscript{2} (normalized laser intensity parameter $a_{0}\approx5$). At optimal compression, the laser pulse duration was measured to be 25~fs using an autocorrelator and a Fastlite Wizzler device~\cite{Oksenhendler2010}. The spectral phase of the laser was then modified using a Fastlite Dazzler AOPDF while keeping all other parameters (e.g., pulse energy) constant. Hereafter, all $D_{3}$ values are given relative to the best-compression value, where $D_{3}<0$ produces pre-pulses and $D_{3}>0$ produces post-pulses. Temporal laser intensity profiles calculated using the measured laser spectrum and selected $D_{3}$ values are shown in Fig.~\ref{fig:setup}(a). Our experimental observations were enabled by the use of a high-contrast laser system that allowed the effect of pulse shape changes to be systematically distinguished from target pre-expansion due to the intrinsic laser contrast \cite{Porat2021}.

The target for these experiments was a continuous liquid H\textsubscript{2}O sheet produced by a glass microfluidic converging nozzle \cite{Crissman2022,Hoffman2022a,Treffert2022a,Faubel2025,Popper2026}. An image of the liquid sheet obtained during in-vacuum operation is shown in Fig.~\ref{fig:setup}(b). At the interaction point the target thickness was approximately 380~nm, calculated from a well-characterized scaling relation developed in Ref.~\cite{Crissman2022}. The laser was focused onto the sheet surface, centered between the rims visible in Fig.~\ref{fig:setup}(b).

The laser-accelerated proton beams were measured by a Thomson parabola ion spectrometer~\cite{Elkind2025} positioned along the target rear surface normal, since for our laser and target parameters we expect the acceleration to have occurred via target normal sheath acceleration (TNSA) \cite{Macchi2013}. We measured proton spectra in collections of 600 shots for each value of applied $D_{3}$. Figure~\ref{fig:setup}(c) presents single-shot spectra for four of these conditions, demonstrating that the acceleration performance was highly stable. These results show that pulses with an optimal amount of added $D_{3}$ are associated with higher proton energies despite their reduced peak intensity.

\begin{figure}
    \centering
    \includegraphics[width=\linewidth]{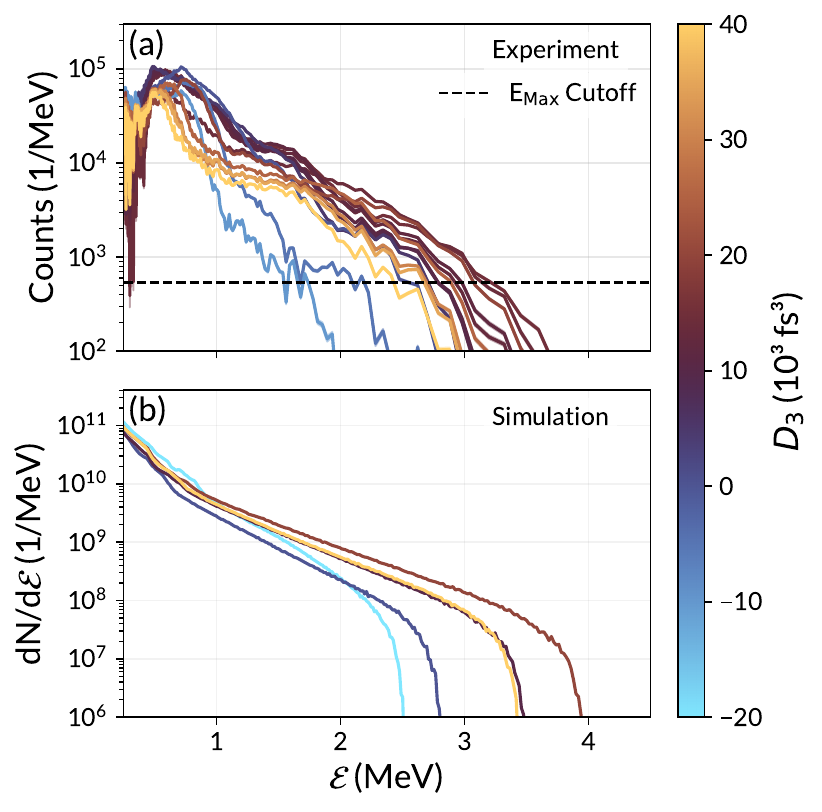}
    \caption{(a) Proton energy spectra measured in the experiment by varying the laser $D_{3}$ from $-10\times10^{3}$~fs\textsuperscript{3} to $40\times10^{3}$~fs\textsuperscript{3}. Each plotted spectrum is computed from the mean and standard error of 600 individual shots. The proton maximum energy was extracted for each shot using a threshold based on the on-shot background level. The average threshold across all shots is indicated with a horizontal line. Pulses with $D_{3}=15\times10^{3}$~fs\textsuperscript{3} produced the highest proton maximum energy of $3.3\pm0.2$~MeV. (b) Spectra from five 3D PIC simulations using laser temporal intensity profiles computed with different values of $D_{3}$ show a similar trend to the experimental data.}
    \label{fig:spectra}
\end{figure}

In Fig.~\ref{fig:spectra}(a), we present experimental proton spectra for $D_{3}$ values in the range of $\left[-10,40\right]\times10^{3}$~fs\textsuperscript{3}. The maximum proton energy of $3.3\pm0.2$~MeV was obtained for $D_{3}=15\times10^{3}$~fs\textsuperscript{3} and constituted a 32\% improvement compared to $D_{3}=0$, consistent with previous work \cite{Ziegler2021}.

To reveal the underlying mechanism, we performed 3D particle-in-cell (PIC) simulations using the code \textsc{EPOCH} \cite{Arber2015} with laser and target parameters matching those used in the experiment and temporal profiles corresponding to the experimentally applied $D_{3}$ values. 
The simulation domain was $L_x\times L_y\times L_z=26\times40\times40$~\unit{\micro\meter\cubed}, and was discretized into $4160\times800\times400$ cells. The electron skin depth of 9~nm was resolved along the laser propagation ($x$) direction with 6.25 nm resolution, while in the $y$ and $z$ directions the resolution was reduced to 50~nm and 100~nm respectively after convergence studies verified that this did not significantly change the maximum proton energy. The laser was linearly polarized with the electric field oscillating in the $y$ direction. The plasma corresponded to fully ionized H\textsubscript{2}O 
with an initial electron density of $n_{e}=3.34\times10^{23}~\mathrm{cm}^{-3}\simeq192n_{c}$ and realistic mass ratios between each species. 
The initial target density profile was a 380~nm thick slab with a short preplasma modeled as an exponential density gradient of scale length $L=\lambda/60$ on both sides.
The peak laser intensity interacted with the target surface at $t=200$~fs for all $D_3$ cases. Proton energy spectra were extracted 800~fs after the peak of the laser pulse, when the acceleration phase had ceased and the particles were propagating ballistically. 

The PIC simulations confirm that the protons are accelerated via TNSA. The laser interacts with the target and rapidly energizes the front surface electrons via $J\times B$ heating, as expected for relativistic ($a_0>1$) linearly polarized laser interactions at normal incidence \cite{Macchi2013}. The resulting hot (100s keV) electron population propagates in the target and escapes on the rear side, establishing a space-charge field exceeding $10^{12}$~V/m that accelerates rear-surface protons to MeV energies. Figure~\ref{fig:spectra}(b) presents proton energy spectra extracted from the PIC simulations. These spectra feature the same trend as the experimental results, with $D_{3}=20\times10^{3}$~fs\textsuperscript{3} yielding the greatest maximum proton energy of 3.9~MeV. This corresponds to a 39\% improvement relative to the $D_{3}=0$~fs\textsuperscript{3} case, in good agreement with the experiment.

\begin{figure*}
    \centering
    \includegraphics[width=\linewidth]{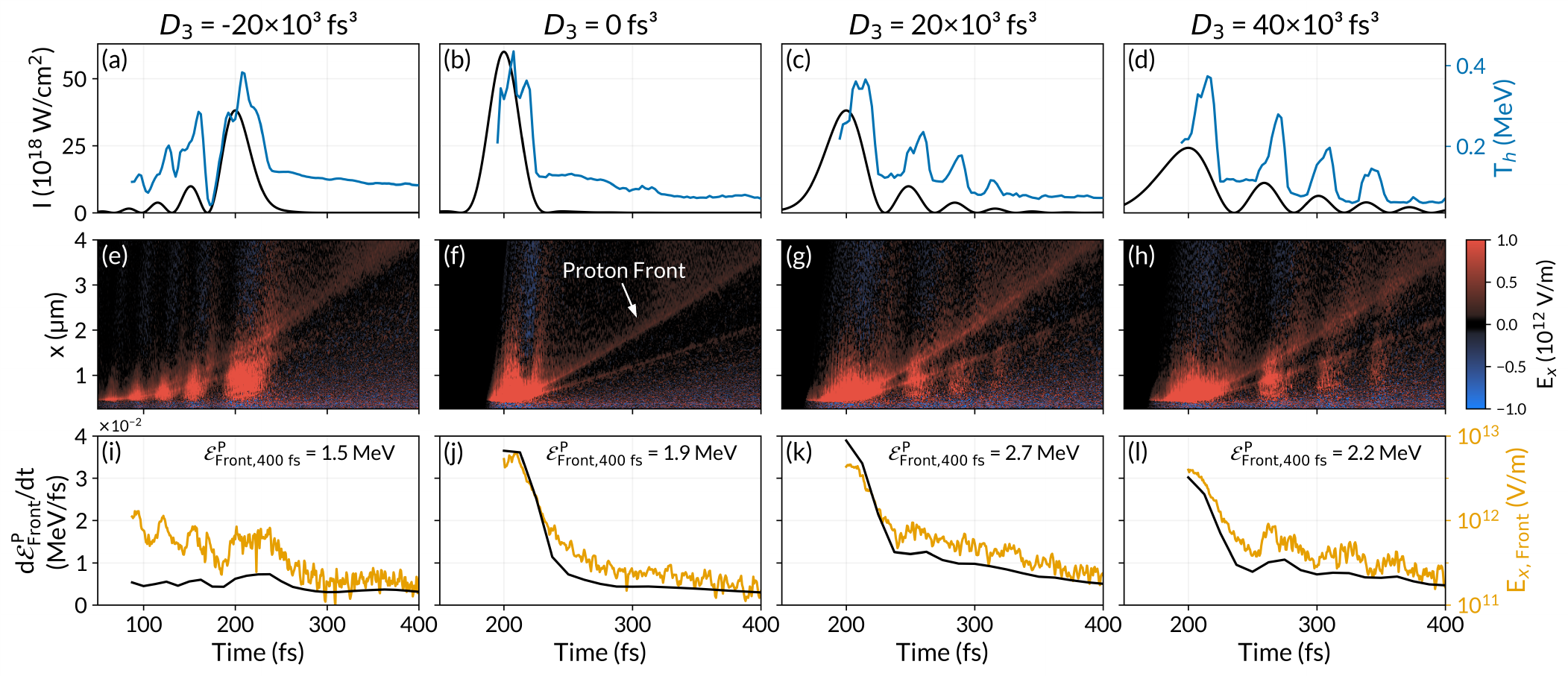}
    \caption{(a--d) Laser temporal intensity profile and hot electron temperature as a function of time for each of the PIC simulations. The peak laser intensity arrives at the target surface at $t=200$~fs in all cases. The laser pulse structure provides successive re-heating of the electron population. (e--h) Longitudinal electric field extracted from each of the PIC simulations. 
    (i--l) Proton energy gain rates at the proton front and longitudinal electric field amplitude $E_{x}$ at the proton front versus time extracted from the PIC simulations. The best-compressed pulse with $D_{3}=0$~fs\textsuperscript{3} produces a strong accelerating field, but it fades rapidly in time. The $D_{3}>0$ cases produce accelerating fields that persist for longer, leading to higher maximum proton energies by the end of the temporal window shown here (inset text).}
    \label{fig:Efields}
\end{figure*}
 
Insights into the underlying dynamics are obtained from the on-axis lineouts of the longitudinal electric field shown in Fig.~\ref{fig:Efields}(e)--(h). For the optimal case of $D_{3}=20\times10^{3}$~fs\textsuperscript{3}, the accelerating fields persist significantly longer despite having a lower peak amplitude. These persistent fields are associated with periodic re-heating of the target electrons by laser post-pulses observed in Fig.~\ref{fig:Efields}(a)--(d) for the $D_{3}>0$ cases. The extended field lifetime prolongs the acceleration phase, allowing the protons to continue gaining energy after the primary TNSA field has decayed. The correspondence between the proton energy-gain rates and the accelerating sheath fields at the proton front positions is shown in Fig.~\ref{fig:Efields}(i)--(l). At the optimal value of $D_{3}=20\times10^{3}$~fs\textsuperscript{3}, the post-pulse timing matches the sheath evolution, sustaining a high energy-gain rate.

\begin{figure}
    \centering
    \includegraphics[width=\linewidth]{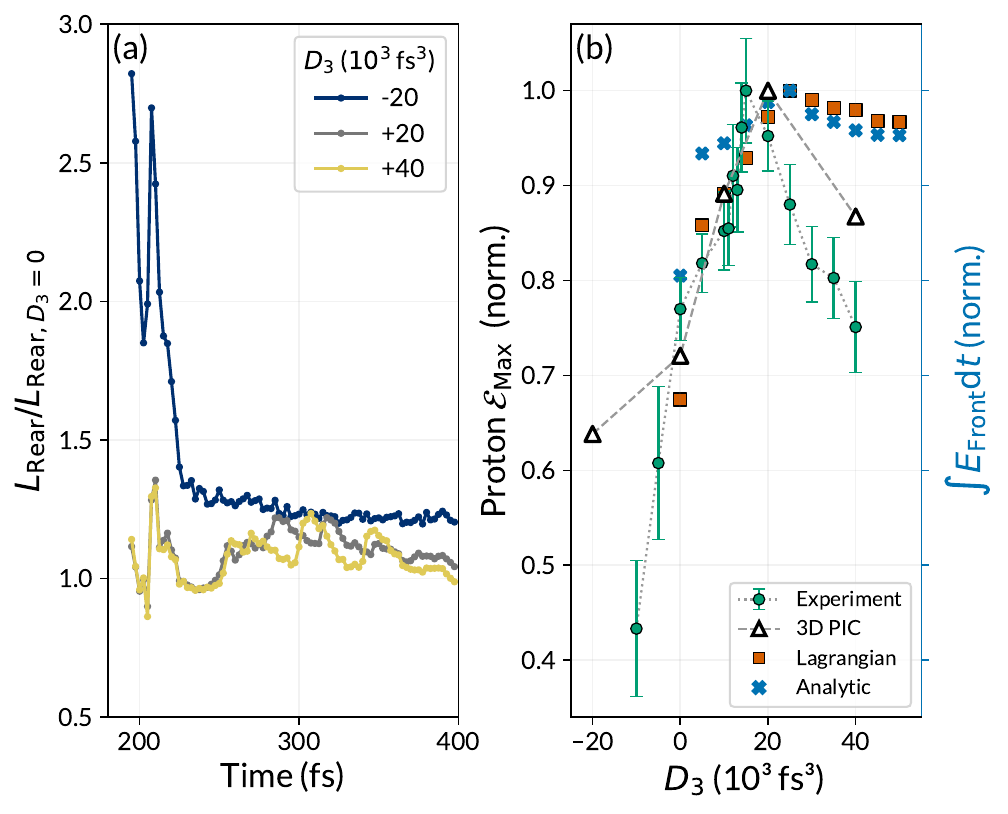}
    \caption{(a) Target rear-surface electron density scale lengths extracted from the PIC simulations for the $D_{3}=\{-20,20,40\}\times 10^3$~fs\textsuperscript{3} cases, normalized by the scale lengths obtained for $D_{3}=0$~fs\textsuperscript{3}. The scale length for $D_{3}=0$~fs\textsuperscript{3} ranged from \qty{0.025}{\micro\meter} at early times to \qty{0.15}{\micro\meter} at late times.
    (b) Maximum proton energy as a function of $D_{3}$. Experimental, PIC, and Lagrangian simulation results all show maxima near $D_{3}=20\times10^{3}$~fs\textsuperscript{3}. Analytic estimates of the time-integrated longitudinal electric field are maximized at $D_{3}=25\times10^{3}$~fs\textsuperscript{3}. Error bars represent 1 standard deviation. Note that all quantities have been separately normalized to emphasize the trend as a function of $D_{3}$.}
    \label{fig:analyticalmodel}
\end{figure}

The asymmetric nature of the pulse temporal structure is a key aspect of our observations. In Fig.~\ref{fig:analyticalmodel}(a), we show the target rear-surface scale length $L_{\mathrm{Rear}}$ extracted from several of the PIC simulations as a function of time, with the $D_{3}=\left\{-20,20,40\right\}\times10^{3}$~fs\textsuperscript{3} cases normalized by the $D_{3}=0$~fs\textsuperscript{3} case. For $D_{3}=-20\times10^{3}$~fs\textsuperscript{3}, heating from pre-pulses produces a longer rear-surface scale length at the $t=200$~fs arrival time of the main laser pulse that, as shown in the left column of Fig.~\ref{fig:Efields}, inhibits the development of strong longitudinal accelerating fields. By contrast, the absence of pre-pulses for $D_{3}=\left\{20,40\right\}\times10^{3}$~fs\textsuperscript{3} allows the target to remain undisturbed until the main laser pulse arrives, permitting the formation of the stronger longitudinal electric field visible in Fig.~\ref{fig:Efields}(k)--(l).

To enable prediction of the optimal $D_{3}$ value for other laser conditions, we develop a simple Lagrangian model of the plasma expansion. The model neglects the details of the laser-target coupling and focuses on the physics controlling the relationship between $D_{3}$ and the proton maximum energy. This 1D model includes O and H as separate species and a time-varying, spatially homogeneous hot electron temperature $T_h$ \cite{Tikhonchuk2005,Bochkarev2006} that scales \cite{Haines2009} as
\begin{equation}
T_h(t)=\alpha[(1+2^{1/2}a_0(t))^{1/2}-1]m_ec^2
\label{eq:scaling_temperature}
\end{equation}
where $m_e$ is the electron mass and $a_0(t)$ is obtained from the laser temporal profile for each $D_{3}$ value. We introduce the empirical scaling factor $\alpha=1/2$ to match the $T_h$ observed in the PIC simulations. 
Supported by the PIC simulation results shown in Fig.~\ref{fig:Efields}(a)--(d), the model assumes that the electron cooling time is much shorter than the temporal variations induced by $a_0(t)$.
The electron density follows a Boltzmann distribution in equilibrium with the electric potential $\Phi$ \cite{Mora2003}
\begin{equation}
n_e(x,t)=n_{e0}\exp\left(\frac{e\Phi(x,t)}{T_h(t)}\right)
\end{equation}
with $e$ the elementary charge and $n_{e0}=Zn_{O}(t=0)+n_{H}(t=0)$ for an H\textsubscript{2}O plasma. The potential is given by the Poisson equation
\begin{equation}
\epsilon_0\partial^2_x\Phi=e(n_e-Zn_O-n_H)
\label{eq:Poisson}
\end{equation}
with $\epsilon_0$ the vacuum permittivity. 
To solve the Poisson equation we use a Newton–Raphson method and invert the resulting tri-diagonal Jacobian with the Thomas method. 
We use the boundary conditions $\Phi=0$ on the left side of the target, and the analytical solution to the electric field produced by the charge separation at the ion front on the right boundary $E_{\rm{Front}}=E_h(t)\sqrt{2n_{e,\rm{Front}}/n_{e0}}$
where $E_h(t)=\sqrt{n_{e0}T_h(t)/\epsilon_0}$, obtained by integrating Eq.~\eqref{eq:Poisson} from $x=x_{\rm{Front}}$ to $x=+\infty$ \cite{Mora2003}. 
The ion species dynamics are then computed from the continuity and momentum conservation equations using a leapfrog algorithm
\begin{align}
d_t n_s+n_s\partial_xu_{x,s}=&\ 0 \\
m_sd_t u_{x,s}=&-Z_se\partial_x\Phi
\end{align}
where $d_t=\partial_t+u_x\partial_x$ is the material derivative and $s$=$\{$H,O$\}$ for hydrogen and oxygen respectively. 

We ran the Lagrangian simulations for a duration of 400~fs, considering a fully ionized ($Z=8$) plasma and using an initial cell size of $\Delta x=\lambda_{D0}/64$ where $\lambda_{D0}$ is the Debye length for $T_h=0.4$~MeV and $n_e=n_{e0}$. 
The results are collectively summarized in Fig.~\ref{fig:analyticalmodel}(b), which shows maximum proton energies as a function of $D_{3}$ from the experiment and from the PIC and Lagrangian simulations. Even in its reduced 1D form, the Lagrangian expansion model captures the enhancement in proton cutoff energy with varying $D_{3}$ and demonstrates the central role of electron re-heating in this process. The predicted optimal value is in good agreement with the optimum from the 3D PIC simulations and the experiment.  
We observe that the Lagrangian simulations overestimate the cutoff energies by a factor of ${\sim}3$ relative to the PIC simulations and experiment. They also overpredict the enhancement at larger $D_3$ values. 
This is because modeling large $D_3$ values requires an accurate description of the plasma expansion at later times, where our assumption of a spatially homogeneous electron temperature breaks down, and where the 1D nature of the model overestimates the electron density and associated electric field at the proton front.

We conclude our analysis with an analytical form for predicting the optimal $D_{3}$ value in a given TNSA scenario. 
By neglecting the oxygen contribution to the proton dynamics, which is justified at times ${>}100$~fs after the peak of the laser pulse according to our Lagrangian simulations,
the electric field can be approximated by \cite{Mora2003}
\begin{equation}
E_{\rm{Front}}(t)\approx\frac{2E_h(t)}{(2e^1 +(\omega_{pH}t)^2)^{1/2}}
\label{eq:analytical_Efront}
\end{equation}
where $e^1$ is Euler's number and $\omega_{pH}=\sqrt{n_He^2/\epsilon_0m_p}$ is the initial proton plasma frequency. 
The integral of Eq.~\eqref{eq:analytical_Efront} over time 
for a range of $D_{3}$ values
is overlaid on Fig.~\ref{fig:analyticalmodel}(b). 
This analytical form obtains the same predicted optimum as the Lagrangian simulations, very near to the optima from PIC and experimental data. This optimum arises from the competition between the acceleration driven by the hot electrons' space-charge field and the weakening of this field due to the decreasing electron density at the expanding proton front. 

In this work we unveiled the role of temporally asymmetric pulse shaping introduced by third-order dispersion in TNSA experiments.
We showed that an optimal value for $D_{3}$ arises from the competition between sustained electron heating and the target's expansion. Further, we developed a simplified model to predict this optimum based on the laser temporal profile. This model was validated with PIC simulations and experimental data. Stretching the laser pulse through $D_{2}$ tuning can also increase ion energies \cite{Varmazyar2025}, but the extended rising edge pre-expands the target and weakens the rear-side accelerating field. An optimal $D_{3}$ instead preserves a steep rising edge, leaving the target intact until the main pulse arrives, while its trailing post-pulses re-heat the electrons and sustain the sheath.
More broadly, our results establish the temporal asymmetry of the drive pulse as a control parameter for TNSA alongside intensity and pulse duration. With the optimal pulse shape now predictable from a simple model, and the hardware needed to produce it already installed in most high-power laser systems, asymmetric pulse shaping offers a direct route to higher proton energies at the multipetawatt facilities now coming online \cite{Radier2022,Li2022c,Yao2025}.

\begin{acknowledgments}
We gratefully acknowledge D.~P.~DePonte and C.~Hampton of the SLAC Sample Environment \& Delivery team, as well as the Tel Aviv University Mechanical Workshop for Research and Development, for timely experimental assistance. G.D.G., G.J., A.M., J.G., S.H.G., and M.G. acknowledge U.S. DOE Office of Science, Fusion Energy Sciences support under FWP Nos.~100182 and 100866, and partial NSF support under Grant Nos.~1632708 and PHY-2308860. G.D.G. also acknowledges the DOE NNSA SSGF program under DE-NA0003960. 
Sandia National Laboratories is a multi-mission laboratory managed and operated by National Technology \& Engineering Solutions of Sandia, LLC (NTESS), a wholly owned subsidiary of Honeywell International Inc., for the U.S. Department of Energy’s National Nuclear Security Administration (DOE/NNSA) under contract DE-NA0003525. This paper describes objective technical results and analysis. Any subjective views or opinions that might be expressed in the paper do not necessarily represent the views of the US Department of Energy or the United States Government.
T.M. acknowledges the Jabotinsky Fellowship of the Ministry of Science and Technology, Israel. This study was supported by United States-Israel Binational Science Foundation (BSF) Grant No.~2022767. Computing resources were provided by the National Energy Research Scientific Computing Center (NERSC), a Department of Energy User Facility, through an ALCC award; the Texas Advanced Computing Center (TACC) at The University of Texas at Austin through an LRAC award; and the EuroHPC Joint Undertaking through a EuroHPC Regular Access call for LUMI, hosted by CSC (Finland) and the LUMI consortium. PIC simulations used \textsc{EPOCH}, developed under UK Engineering and Physical Sciences Research Council (EPSRC) grants EP/G054950/1, EP/G056803/1, EP/G055165/1, and EP/M022463/1. S.H.G. acknowledges the Fulbright Scholar program, sponsored by the U.S. Department of State's Bureau of Educational and Cultural Affairs and USIEF.
\end{acknowledgments}

G.D.G., S.H.G., M.G., and I.P. conceptualized the work. G.D.G. led the experiment in collaboration with G.J., N.P., R.H.L., T.C., M.E., A. Levanon, and A. Levinson. G.D.G. led the analysis of the experimental data. T.M. performed the PIC simulations. A.M. developed the Lagrangian model and performed the theoretical analysis. S.H.G., M.G., and I.P. supervised the work. G.D.G., T.M., A.M., and I.P. wrote the initial manuscript draft, and all coauthors contributed to review and editing of the final manuscript.

\section*{Data Availability Statement}
The data that support the findings of this study are available from the corresponding author upon reasonable request.
\bibliography{Glenn_2026_References_arXiv.bib}

\begin{thebibliography}{37}%
\makeatletter
\providecommand \@ifxundefined [1]{%
 \@ifx{#1\undefined}
}%
\providecommand \@ifnum [1]{%
 \ifnum #1\expandafter \@firstoftwo
 \else \expandafter \@secondoftwo
 \fi
}%
\providecommand \@ifx [1]{%
 \ifx #1\expandafter \@firstoftwo
 \else \expandafter \@secondoftwo
 \fi
}%
\providecommand \natexlab [1]{#1}%
\providecommand \enquote  [1]{``#1''}%
\providecommand \bibnamefont  [1]{#1}%
\providecommand \bibfnamefont [1]{#1}%
\providecommand \citenamefont [1]{#1}%
\providecommand \href@noop [0]{\@secondoftwo}%
\providecommand \href [0]{\begingroup \@sanitize@url \@href}%
\providecommand \@href[1]{\@@startlink{#1}\@@href}%
\providecommand \@@href[1]{\endgroup#1\@@endlink}%
\providecommand \@sanitize@url [0]{\catcode `\\12\catcode `\$12\catcode `\&12\catcode `\#12\catcode `\^12\catcode `\_12\catcode `\%12\relax}%
\providecommand \@@startlink[1]{}%
\providecommand \@@endlink[0]{}%
\providecommand \url  [0]{\begingroup\@sanitize@url \@url }%
\providecommand \@url [1]{\endgroup\@href {#1}{\urlprefix }}%
\providecommand \urlprefix  [0]{URL }%
\providecommand \Eprint [0]{\href }%
\providecommand \doibase [0]{https://doi.org/}%
\providecommand \selectlanguage [0]{\@gobble}%
\providecommand \bibinfo  [0]{\@secondoftwo}%
\providecommand \bibfield  [0]{\@secondoftwo}%
\providecommand \translation [1]{[#1]}%
\providecommand \BibitemOpen [0]{}%
\providecommand \bibitemStop [0]{}%
\providecommand \bibitemNoStop [0]{.\EOS\space}%
\providecommand \EOS [0]{\spacefactor3000\relax}%
\providecommand \BibitemShut  [1]{\csname bibitem#1\endcsname}%
\let\auto@bib@innerbib\@empty
\bibitem [{\citenamefont {Snavely}\ \emph {et~al.}(2000)\citenamefont {Snavely}, \citenamefont {Key}, \citenamefont {Hatchett}, \citenamefont {Cowan}, \citenamefont {Roth}, \citenamefont {Phillips}, \citenamefont {Stoyer}, \citenamefont {Henry}, \citenamefont {Sangster}, \citenamefont {Singh} \emph {et~al.}}]{Snavely2000}%
  \BibitemOpen
  \bibfield  {author} {\bibinfo {author} {\bibfnamefont {R.~A.}\ \bibnamefont {Snavely}}, \bibinfo {author} {\bibfnamefont {M.~H.}\ \bibnamefont {Key}}, \bibinfo {author} {\bibfnamefont {S.~P.}\ \bibnamefont {Hatchett}}, \bibinfo {author} {\bibfnamefont {T.~E.}\ \bibnamefont {Cowan}}, \bibinfo {author} {\bibfnamefont {M.}~\bibnamefont {Roth}}, \bibinfo {author} {\bibfnamefont {T.~W.}\ \bibnamefont {Phillips}}, \bibinfo {author} {\bibfnamefont {M.~A.}\ \bibnamefont {Stoyer}}, \bibinfo {author} {\bibfnamefont {E.~A.}\ \bibnamefont {Henry}}, \bibinfo {author} {\bibfnamefont {T.~C.}\ \bibnamefont {Sangster}}, \bibinfo {author} {\bibfnamefont {M.~S.}\ \bibnamefont {Singh}}, \emph {et~al.},\ }\bibfield  {title} {\bibinfo {title} {Intense high-energy proton beams from petawatt-laser irradiation of solids},\ }\href {https://doi.org/10.1103/PhysRevLett.85.2945} {\bibfield  {journal} {\bibinfo  {journal} {Physical Review Letters}\ }\textbf {\bibinfo {volume} {85}},\ \bibinfo {pages} {2945} (\bibinfo {year}
  {2000})}\BibitemShut {NoStop}%
\bibitem [{\citenamefont {Wilks}\ \emph {et~al.}(2001)\citenamefont {Wilks}, \citenamefont {Langdon}, \citenamefont {Cowan}, \citenamefont {Roth}, \citenamefont {Singh}, \citenamefont {Hatchett}, \citenamefont {Key}, \citenamefont {Pennington}, \citenamefont {MacKinnon},\ and\ \citenamefont {Snavely}}]{Wilks2001}%
  \BibitemOpen
  \bibfield  {author} {\bibinfo {author} {\bibfnamefont {S.~C.}\ \bibnamefont {Wilks}}, \bibinfo {author} {\bibfnamefont {A.~B.}\ \bibnamefont {Langdon}}, \bibinfo {author} {\bibfnamefont {T.~E.}\ \bibnamefont {Cowan}}, \bibinfo {author} {\bibfnamefont {M.}~\bibnamefont {Roth}}, \bibinfo {author} {\bibfnamefont {M.}~\bibnamefont {Singh}}, \bibinfo {author} {\bibfnamefont {S.}~\bibnamefont {Hatchett}}, \bibinfo {author} {\bibfnamefont {M.~H.}\ \bibnamefont {Key}}, \bibinfo {author} {\bibfnamefont {D.}~\bibnamefont {Pennington}}, \bibinfo {author} {\bibfnamefont {A.}~\bibnamefont {MacKinnon}},\ and\ \bibinfo {author} {\bibfnamefont {R.~A.}\ \bibnamefont {Snavely}},\ }\bibfield  {title} {\bibinfo {title} {Energetic proton generation in ultra-intense laser-solid interactions},\ }\href {https://doi.org/10.1063/1.1333697} {\bibfield  {journal} {\bibinfo  {journal} {Physics of Plasmas}\ }\textbf {\bibinfo {volume} {8}},\ \bibinfo {pages} {542} (\bibinfo {year} {2001})}\BibitemShut {NoStop}%
\bibitem [{\citenamefont {Macchi}\ \emph {et~al.}(2013)\citenamefont {Macchi}, \citenamefont {Borghesi},\ and\ \citenamefont {Passoni}}]{Macchi2013}%
  \BibitemOpen
  \bibfield  {author} {\bibinfo {author} {\bibfnamefont {A.}~\bibnamefont {Macchi}}, \bibinfo {author} {\bibfnamefont {M.}~\bibnamefont {Borghesi}},\ and\ \bibinfo {author} {\bibfnamefont {M.}~\bibnamefont {Passoni}},\ }\bibfield  {title} {\bibinfo {title} {Ion acceleration by superintense laser-plasma interaction},\ }\href {https://doi.org/10.1103/RevModPhys.85.751} {\bibfield  {journal} {\bibinfo  {journal} {Reviews of Modern Physics}\ }\textbf {\bibinfo {volume} {85}},\ \bibinfo {pages} {751} (\bibinfo {year} {2013})}\BibitemShut {NoStop}%
\bibitem [{\citenamefont {Ziegler}\ \emph {et~al.}(2024)\citenamefont {Ziegler}, \citenamefont {G{\"o}thel}, \citenamefont {Assenbaum}, \citenamefont {Bernert}, \citenamefont {Brack}, \citenamefont {Cowan}, \citenamefont {Dover}, \citenamefont {Gaus}, \citenamefont {Kluge}, \citenamefont {Kraft} \emph {et~al.}}]{Ziegler2024}%
  \BibitemOpen
  \bibfield  {author} {\bibinfo {author} {\bibfnamefont {T.}~\bibnamefont {Ziegler}}, \bibinfo {author} {\bibfnamefont {I.}~\bibnamefont {G{\"o}thel}}, \bibinfo {author} {\bibfnamefont {S.}~\bibnamefont {Assenbaum}}, \bibinfo {author} {\bibfnamefont {C.}~\bibnamefont {Bernert}}, \bibinfo {author} {\bibfnamefont {F.-E.}\ \bibnamefont {Brack}}, \bibinfo {author} {\bibfnamefont {T.~E.}\ \bibnamefont {Cowan}}, \bibinfo {author} {\bibfnamefont {N.~P.}\ \bibnamefont {Dover}}, \bibinfo {author} {\bibfnamefont {L.}~\bibnamefont {Gaus}}, \bibinfo {author} {\bibfnamefont {T.}~\bibnamefont {Kluge}}, \bibinfo {author} {\bibfnamefont {S.}~\bibnamefont {Kraft}}, \emph {et~al.},\ }\bibfield  {title} {\bibinfo {title} {Laser-driven high-energy proton beams from cascaded acceleration regimes},\ }\href {https://doi.org/10.1038/s41567-024-02505-0} {\bibfield  {journal} {\bibinfo  {journal} {Nature Physics}\ }\textbf {\bibinfo {volume} {20}},\ \bibinfo {pages} {1211} (\bibinfo {year} {2024})}\BibitemShut {NoStop}%
\bibitem [{\citenamefont {Malka}\ \emph {et~al.}(2004)\citenamefont {Malka}, \citenamefont {Fritzler}, \citenamefont {Lefebvre}, \citenamefont {D'Humi{\`e}res}, \citenamefont {Ferrand}, \citenamefont {Grillon}, \citenamefont {Albaret}, \citenamefont {Meyroneinc}, \citenamefont {Chambaret}, \citenamefont {Antonetti} \emph {et~al.}}]{Malka2004}%
  \BibitemOpen
  \bibfield  {author} {\bibinfo {author} {\bibfnamefont {V.}~\bibnamefont {Malka}}, \bibinfo {author} {\bibfnamefont {S.}~\bibnamefont {Fritzler}}, \bibinfo {author} {\bibfnamefont {E.}~\bibnamefont {Lefebvre}}, \bibinfo {author} {\bibfnamefont {E.}~\bibnamefont {D'Humi{\`e}res}}, \bibinfo {author} {\bibfnamefont {R.}~\bibnamefont {Ferrand}}, \bibinfo {author} {\bibfnamefont {G.}~\bibnamefont {Grillon}}, \bibinfo {author} {\bibfnamefont {C.}~\bibnamefont {Albaret}}, \bibinfo {author} {\bibfnamefont {S.}~\bibnamefont {Meyroneinc}}, \bibinfo {author} {\bibfnamefont {J.~P.}\ \bibnamefont {Chambaret}}, \bibinfo {author} {\bibfnamefont {A.}~\bibnamefont {Antonetti}}, \emph {et~al.},\ }\bibfield  {title} {\bibinfo {title} {Practicability of proton therapy using compact laser systems},\ }\href {https://doi.org/10.1118/1.1747751} {\bibfield  {journal} {\bibinfo  {journal} {Medical Physics}\ }\textbf {\bibinfo {volume} {31}},\ \bibinfo {pages} {1587} (\bibinfo {year} {2004})}\BibitemShut {NoStop}%
\bibitem [{\citenamefont {Patel}\ \emph {et~al.}(2003)\citenamefont {Patel}, \citenamefont {Mackinnon}, \citenamefont {Key}, \citenamefont {Cowan}, \citenamefont {Foord}, \citenamefont {Allen}, \citenamefont {Price}, \citenamefont {Ruhl}, \citenamefont {Springer},\ and\ \citenamefont {Stephens}}]{Patel2003}%
  \BibitemOpen
  \bibfield  {author} {\bibinfo {author} {\bibfnamefont {P.}~\bibnamefont {Patel}}, \bibinfo {author} {\bibfnamefont {A.}~\bibnamefont {Mackinnon}}, \bibinfo {author} {\bibfnamefont {M.}~\bibnamefont {Key}}, \bibinfo {author} {\bibfnamefont {T.}~\bibnamefont {Cowan}}, \bibinfo {author} {\bibfnamefont {M.}~\bibnamefont {Foord}}, \bibinfo {author} {\bibfnamefont {M.}~\bibnamefont {Allen}}, \bibinfo {author} {\bibfnamefont {D.}~\bibnamefont {Price}}, \bibinfo {author} {\bibfnamefont {H.}~\bibnamefont {Ruhl}}, \bibinfo {author} {\bibfnamefont {P.}~\bibnamefont {Springer}},\ and\ \bibinfo {author} {\bibfnamefont {R.}~\bibnamefont {Stephens}},\ }\bibfield  {title} {\bibinfo {title} {Isochoric {{Heating}} of {{Solid-Density Matter}} with an {{Ultrafast Proton Beam}}},\ }\href {https://doi.org/10.1103/PhysRevLett.91.125004} {\bibfield  {journal} {\bibinfo  {journal} {Physical Review Letters}\ }\textbf {\bibinfo {volume} {91}},\ \bibinfo {pages} {125004} (\bibinfo {year} {2003})}\BibitemShut {NoStop}%
\bibitem [{\citenamefont {Schaeffer}\ \emph {et~al.}(2023)\citenamefont {Schaeffer}, \citenamefont {Bott}, \citenamefont {Borghesi}, \citenamefont {Flippo}, \citenamefont {Fox}, \citenamefont {Fuchs}, \citenamefont {Li}, \citenamefont {S{\'e}guin}, \citenamefont {Park}, \citenamefont {Tzeferacos} \emph {et~al.}}]{Schaeffer2023}%
  \BibitemOpen
  \bibfield  {author} {\bibinfo {author} {\bibfnamefont {D.~B.}\ \bibnamefont {Schaeffer}}, \bibinfo {author} {\bibfnamefont {A.~F.~A.}\ \bibnamefont {Bott}}, \bibinfo {author} {\bibfnamefont {M.}~\bibnamefont {Borghesi}}, \bibinfo {author} {\bibfnamefont {K.}~\bibnamefont {Flippo}}, \bibinfo {author} {\bibfnamefont {W.}~\bibnamefont {Fox}}, \bibinfo {author} {\bibfnamefont {J.}~\bibnamefont {Fuchs}}, \bibinfo {author} {\bibfnamefont {C.}~\bibnamefont {Li}}, \bibinfo {author} {\bibfnamefont {F.~H.}\ \bibnamefont {S{\'e}guin}}, \bibinfo {author} {\bibfnamefont {H.-S.}\ \bibnamefont {Park}}, \bibinfo {author} {\bibfnamefont {P.}~\bibnamefont {Tzeferacos}}, \emph {et~al.},\ }\bibfield  {title} {\bibinfo {title} {Proton imaging of high-energy-density laboratory plasmas},\ }\href {https://doi.org/10.1103/RevModPhys.95.045007} {\bibfield  {journal} {\bibinfo  {journal} {Reviews of Modern Physics}\ }\textbf {\bibinfo {volume} {95}},\ \bibinfo {pages} {045007} (\bibinfo {year} {2023})}\BibitemShut {NoStop}%
\bibitem [{\citenamefont {Barberio}\ \emph {et~al.}(2018)\citenamefont {Barberio}, \citenamefont {Scisci{\`o}}, \citenamefont {Valli{\`e}res}, \citenamefont {Cardelli}, \citenamefont {Chen}, \citenamefont {Famulari}, \citenamefont {Gangolf}, \citenamefont {Revet}, \citenamefont {Schiavi}, \citenamefont {Senzacqua} \emph {et~al.}}]{Barberio2018}%
  \BibitemOpen
  \bibfield  {author} {\bibinfo {author} {\bibfnamefont {M.}~\bibnamefont {Barberio}}, \bibinfo {author} {\bibfnamefont {M.}~\bibnamefont {Scisci{\`o}}}, \bibinfo {author} {\bibfnamefont {S.}~\bibnamefont {Valli{\`e}res}}, \bibinfo {author} {\bibfnamefont {F.}~\bibnamefont {Cardelli}}, \bibinfo {author} {\bibfnamefont {S.~N.}\ \bibnamefont {Chen}}, \bibinfo {author} {\bibfnamefont {G.}~\bibnamefont {Famulari}}, \bibinfo {author} {\bibfnamefont {T.}~\bibnamefont {Gangolf}}, \bibinfo {author} {\bibfnamefont {G.}~\bibnamefont {Revet}}, \bibinfo {author} {\bibfnamefont {A.}~\bibnamefont {Schiavi}}, \bibinfo {author} {\bibfnamefont {M.}~\bibnamefont {Senzacqua}}, \emph {et~al.},\ }\bibfield  {title} {\bibinfo {title} {Laser-accelerated particle beams for stress testing of materials},\ }\href {https://doi.org/10.1038/s41467-017-02675-x} {\bibfield  {journal} {\bibinfo  {journal} {Nature Communications}\ }\textbf {\bibinfo {volume} {9}},\ \bibinfo {pages} {372} (\bibinfo {year} {2018})}\BibitemShut {NoStop}%
\bibitem [{\citenamefont {Schwoerer}\ \emph {et~al.}(2006)\citenamefont {Schwoerer}, \citenamefont {Pfotenhauer}, \citenamefont {J{\"a}ckel}, \citenamefont {Amthor}, \citenamefont {Liesfeld}, \citenamefont {Ziegler}, \citenamefont {Sauerbrey}, \citenamefont {Ledingham},\ and\ \citenamefont {Esirkepov}}]{Schwoerer2006}%
  \BibitemOpen
  \bibfield  {author} {\bibinfo {author} {\bibfnamefont {H.}~\bibnamefont {Schwoerer}}, \bibinfo {author} {\bibfnamefont {S.}~\bibnamefont {Pfotenhauer}}, \bibinfo {author} {\bibfnamefont {O.}~\bibnamefont {J{\"a}ckel}}, \bibinfo {author} {\bibfnamefont {K.~U.}\ \bibnamefont {Amthor}}, \bibinfo {author} {\bibfnamefont {B.}~\bibnamefont {Liesfeld}}, \bibinfo {author} {\bibfnamefont {W.}~\bibnamefont {Ziegler}}, \bibinfo {author} {\bibfnamefont {R.}~\bibnamefont {Sauerbrey}}, \bibinfo {author} {\bibfnamefont {K.~W.}\ \bibnamefont {Ledingham}},\ and\ \bibinfo {author} {\bibfnamefont {T.}~\bibnamefont {Esirkepov}},\ }\bibfield  {title} {\bibinfo {title} {Laser-plasma acceleration of quasi-monoenergetic protons from microstructured targets},\ }\href {https://doi.org/10.1038/nature04492} {\bibfield  {journal} {\bibinfo  {journal} {Nature}\ }\textbf {\bibinfo {volume} {439}},\ \bibinfo {pages} {445} (\bibinfo {year} {2006})}\BibitemShut {NoStop}%
\bibitem [{\citenamefont {Zeil}\ \emph {et~al.}(2010)\citenamefont {Zeil}, \citenamefont {Kraft}, \citenamefont {Bock}, \citenamefont {Bussmann}, \citenamefont {Cowan}, \citenamefont {Kluge}, \citenamefont {Metzkes}, \citenamefont {Richter}, \citenamefont {Sauerbrey},\ and\ \citenamefont {Schramm}}]{Zeil2010}%
  \BibitemOpen
  \bibfield  {author} {\bibinfo {author} {\bibfnamefont {K.}~\bibnamefont {Zeil}}, \bibinfo {author} {\bibfnamefont {S.~D.}\ \bibnamefont {Kraft}}, \bibinfo {author} {\bibfnamefont {S.}~\bibnamefont {Bock}}, \bibinfo {author} {\bibfnamefont {M.}~\bibnamefont {Bussmann}}, \bibinfo {author} {\bibfnamefont {T.~E.}\ \bibnamefont {Cowan}}, \bibinfo {author} {\bibfnamefont {T.}~\bibnamefont {Kluge}}, \bibinfo {author} {\bibfnamefont {J.}~\bibnamefont {Metzkes}}, \bibinfo {author} {\bibfnamefont {T.}~\bibnamefont {Richter}}, \bibinfo {author} {\bibfnamefont {R.}~\bibnamefont {Sauerbrey}},\ and\ \bibinfo {author} {\bibfnamefont {U.}~\bibnamefont {Schramm}},\ }\bibfield  {title} {\bibinfo {title} {The scaling of proton energies in ultrashort pulse laser plasma acceleration},\ }\href {https://doi.org/10.1088/1367-2630/12/4/045015} {\bibfield  {journal} {\bibinfo  {journal} {New Journal of Physics}\ }\textbf {\bibinfo {volume} {12}},\ \bibinfo {pages} {045015} (\bibinfo {year} {2010})}\BibitemShut {NoStop}%
\bibitem [{\citenamefont {Kaymak}\ \emph {et~al.}(2019)\citenamefont {Kaymak}, \citenamefont {Aktan}, \citenamefont {Cerchez}, \citenamefont {Elkin}, \citenamefont {Papenheim}, \citenamefont {Prasad}, \citenamefont {Pukhov}, \citenamefont {Scheer}, \citenamefont {Schroer}, \citenamefont {Willi} \emph {et~al.}}]{Kaymak2019}%
  \BibitemOpen
  \bibfield  {author} {\bibinfo {author} {\bibfnamefont {V.}~\bibnamefont {Kaymak}}, \bibinfo {author} {\bibfnamefont {E.}~\bibnamefont {Aktan}}, \bibinfo {author} {\bibfnamefont {M.}~\bibnamefont {Cerchez}}, \bibinfo {author} {\bibfnamefont {B.}~\bibnamefont {Elkin}}, \bibinfo {author} {\bibfnamefont {M.}~\bibnamefont {Papenheim}}, \bibinfo {author} {\bibfnamefont {R.}~\bibnamefont {Prasad}}, \bibinfo {author} {\bibfnamefont {A.}~\bibnamefont {Pukhov}}, \bibinfo {author} {\bibfnamefont {H.~C.}\ \bibnamefont {Scheer}}, \bibinfo {author} {\bibfnamefont {A.~M.}\ \bibnamefont {Schroer}}, \bibinfo {author} {\bibfnamefont {O.}~\bibnamefont {Willi}}, \emph {et~al.},\ }\bibfield  {title} {\bibinfo {title} {Boosted acceleration of protons by tailored ultra-thin foil targets},\ }\href {https://doi.org/10.1038/s41598-019-55011-2} {\bibfield  {journal} {\bibinfo  {journal} {Scientific Reports}\ }\textbf {\bibinfo {volume} {9}},\ \bibinfo {pages} {18672} (\bibinfo {year} {2019})}\BibitemShut {NoStop}%
\bibitem [{\citenamefont {Dover}\ \emph {et~al.}(2023)\citenamefont {Dover}, \citenamefont {Ziegler}, \citenamefont {Assenbaum}, \citenamefont {Bernert}, \citenamefont {Brack}, \citenamefont {Bock}, \citenamefont {Cowan}, \citenamefont {Ditter}, \citenamefont {Garten}, \citenamefont {Gaus} \emph {et~al.}}]{Dover2023}%
  \BibitemOpen
  \bibfield  {author} {\bibinfo {author} {\bibfnamefont {N.}~\bibnamefont {Dover}}, \bibinfo {author} {\bibfnamefont {T.}~\bibnamefont {Ziegler}}, \bibinfo {author} {\bibfnamefont {S.}~\bibnamefont {Assenbaum}}, \bibinfo {author} {\bibfnamefont {C.}~\bibnamefont {Bernert}}, \bibinfo {author} {\bibfnamefont {F.-E.}\ \bibnamefont {Brack}}, \bibinfo {author} {\bibfnamefont {S.}~\bibnamefont {Bock}}, \bibinfo {author} {\bibfnamefont {T.}~\bibnamefont {Cowan}}, \bibinfo {author} {\bibfnamefont {E.}~\bibnamefont {Ditter}}, \bibinfo {author} {\bibfnamefont {M.}~\bibnamefont {Garten}}, \bibinfo {author} {\bibfnamefont {L.}~\bibnamefont {Gaus}}, \emph {et~al.},\ }\bibfield  {title} {\bibinfo {title} {Enhanced ion acceleration from transparency-driven foils demonstrated at two ultraintense laser facilities},\ }\href {https://doi.org/10.1038/s41377-023-01083-9} {\bibfield  {journal} {\bibinfo  {journal} {Light: Science \& Applications}\ }\textbf {\bibinfo {volume} {12}},\ \bibinfo {pages} {71} (\bibinfo {year}
  {2023})}\BibitemShut {NoStop}%
\bibitem [{\citenamefont {Ziegler}\ \emph {et~al.}(2021)\citenamefont {Ziegler}, \citenamefont {Albach}, \citenamefont {Bernert}, \citenamefont {Bock}, \citenamefont {Brack}, \citenamefont {Cowan}, \citenamefont {Dover}, \citenamefont {Garten}, \citenamefont {Gaus}, \citenamefont {Gebhardt} \emph {et~al.}}]{Ziegler2021}%
  \BibitemOpen
  \bibfield  {author} {\bibinfo {author} {\bibfnamefont {T.}~\bibnamefont {Ziegler}}, \bibinfo {author} {\bibfnamefont {D.}~\bibnamefont {Albach}}, \bibinfo {author} {\bibfnamefont {C.}~\bibnamefont {Bernert}}, \bibinfo {author} {\bibfnamefont {S.}~\bibnamefont {Bock}}, \bibinfo {author} {\bibfnamefont {F.-E.}\ \bibnamefont {Brack}}, \bibinfo {author} {\bibfnamefont {T.~E.}\ \bibnamefont {Cowan}}, \bibinfo {author} {\bibfnamefont {N.~P.}\ \bibnamefont {Dover}}, \bibinfo {author} {\bibfnamefont {M.}~\bibnamefont {Garten}}, \bibinfo {author} {\bibfnamefont {L.}~\bibnamefont {Gaus}}, \bibinfo {author} {\bibfnamefont {R.}~\bibnamefont {Gebhardt}}, \emph {et~al.},\ }\bibfield  {title} {\bibinfo {title} {Proton beam quality enhancement by spectral phase control of a {{PW}}-class laser system},\ }\href {https://doi.org/10.1038/s41598-021-86547-x} {\bibfield  {journal} {\bibinfo  {journal} {Scientific Reports}\ }\textbf {\bibinfo {volume} {11}},\ \bibinfo {pages} {7338} (\bibinfo {year} {2021})}\BibitemShut {NoStop}%
\bibitem [{\citenamefont {Permogorov}\ \emph {et~al.}(2022)\citenamefont {Permogorov}, \citenamefont {Cantono}, \citenamefont {Guenot}, \citenamefont {Persson},\ and\ \citenamefont {Wahlstr{\"o}m}}]{Permogorov2022}%
  \BibitemOpen
  \bibfield  {author} {\bibinfo {author} {\bibfnamefont {A.}~\bibnamefont {Permogorov}}, \bibinfo {author} {\bibfnamefont {G.}~\bibnamefont {Cantono}}, \bibinfo {author} {\bibfnamefont {D.}~\bibnamefont {Guenot}}, \bibinfo {author} {\bibfnamefont {A.}~\bibnamefont {Persson}},\ and\ \bibinfo {author} {\bibfnamefont {C.-G.}\ \bibnamefont {Wahlstr{\"o}m}},\ }\bibfield  {title} {\bibinfo {title} {Effects of pulse chirp on laser-driven proton acceleration},\ }\href {https://doi.org/10.1038/s41598-022-07019-4} {\bibfield  {journal} {\bibinfo  {journal} {Scientific Reports}\ }\textbf {\bibinfo {volume} {12}},\ \bibinfo {pages} {3031} (\bibinfo {year} {2022})}\BibitemShut {NoStop}%
\bibitem [{\citenamefont {Psikal}(2024)}]{Psikal2024}%
  \BibitemOpen
  \bibfield  {author} {\bibinfo {author} {\bibfnamefont {J.}~\bibnamefont {Psikal}},\ }\bibfield  {title} {\bibinfo {title} {Effect of the rising edge of ultrashort laser pulse on the target normal sheath acceleration of ions},\ }\href {https://doi.org/10.1088/1361-6587/ad268d} {\bibfield  {journal} {\bibinfo  {journal} {Plasma Physics and Controlled Fusion}\ }\textbf {\bibinfo {volume} {66}},\ \bibinfo {pages} {045007} (\bibinfo {year} {2024})}\BibitemShut {NoStop}%
\bibitem [{\citenamefont {Varmazyar}\ \emph {et~al.}(2025)\citenamefont {Varmazyar}, \citenamefont {L{\'e}cz}, \citenamefont {T{\'o}th}, \citenamefont {Gilinger}, \citenamefont {Nagy}, \citenamefont {Csontos}, \citenamefont {F{\"u}le},\ and\ \citenamefont {Osvay}}]{Varmazyar2025}%
  \BibitemOpen
  \bibfield  {author} {\bibinfo {author} {\bibfnamefont {P.}~\bibnamefont {Varmazyar}}, \bibinfo {author} {\bibfnamefont {Z.}~\bibnamefont {L{\'e}cz}}, \bibinfo {author} {\bibfnamefont {S.}~\bibnamefont {T{\'o}th}}, \bibinfo {author} {\bibfnamefont {T.}~\bibnamefont {Gilinger}}, \bibinfo {author} {\bibfnamefont {B.}~\bibnamefont {Nagy}}, \bibinfo {author} {\bibfnamefont {J.}~\bibnamefont {Csontos}}, \bibinfo {author} {\bibfnamefont {M.}~\bibnamefont {F{\"u}le}},\ and\ \bibinfo {author} {\bibfnamefont {K.}~\bibnamefont {Osvay}},\ }\bibfield  {title} {\bibinfo {title} {Distinguished role of the laser pulse temporal structure on deuteron acceleration},\ }\href {https://doi.org/10.1038/s42005-025-02271-2} {\bibfield  {journal} {\bibinfo  {journal} {Communications Physics}\ }\textbf {\bibinfo {volume} {8}},\ \bibinfo {pages} {350} (\bibinfo {year} {2025})}\BibitemShut {NoStop}%
\bibitem [{\citenamefont {Tayyab}\ \emph {et~al.}(2018)\citenamefont {Tayyab}, \citenamefont {Bagchi}, \citenamefont {Chakera}, \citenamefont {Khan},\ and\ \citenamefont {Naik}}]{Tayyab2018}%
  \BibitemOpen
  \bibfield  {author} {\bibinfo {author} {\bibfnamefont {M.}~\bibnamefont {Tayyab}}, \bibinfo {author} {\bibfnamefont {S.}~\bibnamefont {Bagchi}}, \bibinfo {author} {\bibfnamefont {J.~A.}\ \bibnamefont {Chakera}}, \bibinfo {author} {\bibfnamefont {R.~A.}\ \bibnamefont {Khan}},\ and\ \bibinfo {author} {\bibfnamefont {P.~A.}\ \bibnamefont {Naik}},\ }\bibfield  {title} {\bibinfo {title} {Effect of temporally modified ultra-short laser pulses on ion acceleration from thin foil targets},\ }\href {https://doi.org/10.1063/1.5037260} {\bibfield  {journal} {\bibinfo  {journal} {Physics of Plasmas}\ }\textbf {\bibinfo {volume} {25}},\ \bibinfo {pages} {083113} (\bibinfo {year} {2018})}\BibitemShut {NoStop}%
\bibitem [{\citenamefont {Glenn}\ \emph {et~al.}(2026)\citenamefont {Glenn}, \citenamefont {Treffert}, \citenamefont {Ahmed}, \citenamefont {Astbury}, \citenamefont {Borghesi}, \citenamefont {Bourgeois}, \citenamefont {Curry}, \citenamefont {Dann}, \citenamefont {DiIorio}, \citenamefont {Dover} \emph {et~al.}}]{Glenn2026}%
  \BibitemOpen
  \bibfield  {author} {\bibinfo {author} {\bibfnamefont {G.~D.}\ \bibnamefont {Glenn}}, \bibinfo {author} {\bibfnamefont {F.}~\bibnamefont {Treffert}}, \bibinfo {author} {\bibfnamefont {H.}~\bibnamefont {Ahmed}}, \bibinfo {author} {\bibfnamefont {S.}~\bibnamefont {Astbury}}, \bibinfo {author} {\bibfnamefont {M.}~\bibnamefont {Borghesi}}, \bibinfo {author} {\bibfnamefont {N.}~\bibnamefont {Bourgeois}}, \bibinfo {author} {\bibfnamefont {C.~B.}\ \bibnamefont {Curry}}, \bibinfo {author} {\bibfnamefont {S.~J.~D.}\ \bibnamefont {Dann}}, \bibinfo {author} {\bibfnamefont {S.}~\bibnamefont {DiIorio}}, \bibinfo {author} {\bibfnamefont {N.~P.}\ \bibnamefont {Dover}}, \emph {et~al.},\ }\bibfield  {title} {\bibinfo {title} {Characterization and automated optimization of laser-driven proton beams from converging liquid sheet jet targets},\ }\href {https://doi.org/10.1103/ggsf-hkm1} {\bibfield  {journal} {\bibinfo  {journal} {Physical Review Research}\ }\textbf {\bibinfo {volume} {8}},\ \bibinfo {pages} {013101} (\bibinfo
  {year} {2026})}\BibitemShut {NoStop}%
\bibitem [{\citenamefont {Porat}\ \emph {et~al.}(2019)\citenamefont {Porat}, \citenamefont {Levanon}, \citenamefont {Roitman}, \citenamefont {Cohen}, \citenamefont {Louzon},\ and\ \citenamefont {Pomerantz}}]{Porat2019}%
  \BibitemOpen
  \bibfield  {author} {\bibinfo {author} {\bibfnamefont {E.}~\bibnamefont {Porat}}, \bibinfo {author} {\bibfnamefont {A.}~\bibnamefont {Levanon}}, \bibinfo {author} {\bibfnamefont {D.}~\bibnamefont {Roitman}}, \bibinfo {author} {\bibfnamefont {I.}~\bibnamefont {Cohen}}, \bibinfo {author} {\bibfnamefont {R.}~\bibnamefont {Louzon}},\ and\ \bibinfo {author} {\bibfnamefont {I.}~\bibnamefont {Pomerantz}},\ }\bibfield  {title} {\bibinfo {title} {Towards direct-laser-production of relativistic surface harmonics},\ }in\ \href {https://doi.org/10.1117/12.2520905} {\emph {\bibinfo {booktitle} {Relativistic {{Plasma Waves}} and {{Particle Beams}} as {{Coherent}} and {{Incoherent Radiation Sources III}}}}},\ Vol.\ \bibinfo {volume} {11036},\ \bibinfo {editor} {edited by\ \bibinfo {editor} {\bibfnamefont {D.~A.}\ \bibnamefont {Jaroszynski}}\ and\ \bibinfo {editor} {\bibfnamefont {M.}~\bibnamefont {Hur}}}\ (\bibinfo  {publisher} {SPIE},\ \bibinfo {year} {2019})\BibitemShut {NoStop}%
\bibitem [{\citenamefont {Oksenhendler}\ \emph {et~al.}(2010)\citenamefont {Oksenhendler}, \citenamefont {Coudreau}, \citenamefont {Forget}, \citenamefont {Crozatier}, \citenamefont {Grabielle}, \citenamefont {Herzog}, \citenamefont {Gobert},\ and\ \citenamefont {Kaplan}}]{Oksenhendler2010}%
  \BibitemOpen
  \bibfield  {author} {\bibinfo {author} {\bibfnamefont {T.}~\bibnamefont {Oksenhendler}}, \bibinfo {author} {\bibfnamefont {S.}~\bibnamefont {Coudreau}}, \bibinfo {author} {\bibfnamefont {N.}~\bibnamefont {Forget}}, \bibinfo {author} {\bibfnamefont {V.}~\bibnamefont {Crozatier}}, \bibinfo {author} {\bibfnamefont {S.}~\bibnamefont {Grabielle}}, \bibinfo {author} {\bibfnamefont {R.}~\bibnamefont {Herzog}}, \bibinfo {author} {\bibfnamefont {O.}~\bibnamefont {Gobert}},\ and\ \bibinfo {author} {\bibfnamefont {D.}~\bibnamefont {Kaplan}},\ }\bibfield  {title} {\bibinfo {title} {Self-referenced spectral interferometry},\ }\href {https://doi.org/10.1007/s00340-010-3916-y} {\bibfield  {journal} {\bibinfo  {journal} {Applied Physics B}\ }\textbf {\bibinfo {volume} {99}},\ \bibinfo {pages} {7} (\bibinfo {year} {2010})}\BibitemShut {NoStop}%
\bibitem [{\citenamefont {Porat}\ \emph {et~al.}(2021)\citenamefont {Porat}, \citenamefont {Yehuda}, \citenamefont {Cohen}, \citenamefont {Levanon},\ and\ \citenamefont {Pomerantz}}]{Porat2021}%
  \BibitemOpen
  \bibfield  {author} {\bibinfo {author} {\bibfnamefont {E.}~\bibnamefont {Porat}}, \bibinfo {author} {\bibfnamefont {H.}~\bibnamefont {Yehuda}}, \bibinfo {author} {\bibfnamefont {I.}~\bibnamefont {Cohen}}, \bibinfo {author} {\bibfnamefont {A.}~\bibnamefont {Levanon}},\ and\ \bibinfo {author} {\bibfnamefont {I.}~\bibnamefont {Pomerantz}},\ }\bibfield  {title} {\bibinfo {title} {Diffraction-limited coherent wake emission},\ }\href {https://doi.org/10.1103/PhysRevResearch.3.L032059} {\bibfield  {journal} {\bibinfo  {journal} {Physical Review Research}\ }\textbf {\bibinfo {volume} {3}},\ \bibinfo {pages} {L032059} (\bibinfo {year} {2021})}\BibitemShut {NoStop}%
\bibitem [{\citenamefont {Crissman}\ \emph {et~al.}(2022)\citenamefont {Crissman}, \citenamefont {Mo}, \citenamefont {Chen}, \citenamefont {Yang}, \citenamefont {Huyke}, \citenamefont {Glenzer}, \citenamefont {Ledbetter}, \citenamefont {F.~Nunes}, \citenamefont {Ng}, \citenamefont {Wang} \emph {et~al.}}]{Crissman2022}%
  \BibitemOpen
  \bibfield  {author} {\bibinfo {author} {\bibfnamefont {C.~J.}\ \bibnamefont {Crissman}}, \bibinfo {author} {\bibfnamefont {M.}~\bibnamefont {Mo}}, \bibinfo {author} {\bibfnamefont {Z.}~\bibnamefont {Chen}}, \bibinfo {author} {\bibfnamefont {J.}~\bibnamefont {Yang}}, \bibinfo {author} {\bibfnamefont {D.~A.}\ \bibnamefont {Huyke}}, \bibinfo {author} {\bibfnamefont {S.~H.}\ \bibnamefont {Glenzer}}, \bibinfo {author} {\bibfnamefont {K.}~\bibnamefont {Ledbetter}}, \bibinfo {author} {\bibfnamefont {J.~P.}\ \bibnamefont {F.~Nunes}}, \bibinfo {author} {\bibfnamefont {M.~L.}\ \bibnamefont {Ng}}, \bibinfo {author} {\bibfnamefont {H.}~\bibnamefont {Wang}}, \emph {et~al.},\ }\bibfield  {title} {\bibinfo {title} {Sub-micron thick liquid sheets produced by isotropically etched glass nozzles},\ }\href {https://doi.org/10.1039/D1LC00757B} {\bibfield  {journal} {\bibinfo  {journal} {Lab on a Chip}\ }\textbf {\bibinfo {volume} {22}},\ \bibinfo {pages} {1365} (\bibinfo {year} {2022})}\BibitemShut {NoStop}%
\bibitem [{\citenamefont {Hoffman}\ \emph {et~al.}(2022)\citenamefont {Hoffman}, \citenamefont {Van~Driel}, \citenamefont {Kroll}, \citenamefont {Crissman}, \citenamefont {Ryland}, \citenamefont {Nelson}, \citenamefont {Cordones}, \citenamefont {Koralek},\ and\ \citenamefont {DePonte}}]{Hoffman2022a}%
  \BibitemOpen
  \bibfield  {author} {\bibinfo {author} {\bibfnamefont {D.~J.}\ \bibnamefont {Hoffman}}, \bibinfo {author} {\bibfnamefont {T.~B.}\ \bibnamefont {Van~Driel}}, \bibinfo {author} {\bibfnamefont {T.}~\bibnamefont {Kroll}}, \bibinfo {author} {\bibfnamefont {C.~J.}\ \bibnamefont {Crissman}}, \bibinfo {author} {\bibfnamefont {E.~S.}\ \bibnamefont {Ryland}}, \bibinfo {author} {\bibfnamefont {K.~J.}\ \bibnamefont {Nelson}}, \bibinfo {author} {\bibfnamefont {A.~A.}\ \bibnamefont {Cordones}}, \bibinfo {author} {\bibfnamefont {J.~D.}\ \bibnamefont {Koralek}},\ and\ \bibinfo {author} {\bibfnamefont {D.~P.}\ \bibnamefont {DePonte}},\ }\bibfield  {title} {\bibinfo {title} {Microfluidic liquid sheets as large-area targets for high repetition {{XFELs}}},\ }\href {https://doi.org/10.3389/fmolb.2022.1048932} {\bibfield  {journal} {\bibinfo  {journal} {Frontiers in Molecular Biosciences}\ }\textbf {\bibinfo {volume} {9}},\ \bibinfo {pages} {1048932} (\bibinfo {year} {2022})}\BibitemShut {NoStop}%
\bibitem [{\citenamefont {Treffert}\ \emph {et~al.}(2022)\citenamefont {Treffert}, \citenamefont {Glenn}, \citenamefont {Chou}, \citenamefont {Crissman}, \citenamefont {Curry}, \citenamefont {DePonte}, \citenamefont {Fiuza}, \citenamefont {Hartley}, \citenamefont {{Ofori-Okai}}, \citenamefont {Roth} \emph {et~al.}}]{Treffert2022a}%
  \BibitemOpen
  \bibfield  {author} {\bibinfo {author} {\bibfnamefont {F.}~\bibnamefont {Treffert}}, \bibinfo {author} {\bibfnamefont {G.~D.}\ \bibnamefont {Glenn}}, \bibinfo {author} {\bibfnamefont {H.-G.~J.}\ \bibnamefont {Chou}}, \bibinfo {author} {\bibfnamefont {C.}~\bibnamefont {Crissman}}, \bibinfo {author} {\bibfnamefont {C.~B.}\ \bibnamefont {Curry}}, \bibinfo {author} {\bibfnamefont {D.~P.}\ \bibnamefont {DePonte}}, \bibinfo {author} {\bibfnamefont {F.}~\bibnamefont {Fiuza}}, \bibinfo {author} {\bibfnamefont {N.~J.}\ \bibnamefont {Hartley}}, \bibinfo {author} {\bibfnamefont {B.}~\bibnamefont {{Ofori-Okai}}}, \bibinfo {author} {\bibfnamefont {M.}~\bibnamefont {Roth}}, \emph {et~al.},\ }\bibfield  {title} {\bibinfo {title} {Ambient-temperature liquid jet targets for high-repetition-rate {{HED}} discovery science},\ }\href {https://doi.org/10.1063/5.0097857} {\bibfield  {journal} {\bibinfo  {journal} {Physics of Plasmas}\ }\textbf {\bibinfo {volume} {29}},\ \bibinfo {pages} {123105} (\bibinfo {year}
  {2022})}\BibitemShut {NoStop}%
\bibitem [{\citenamefont {Faubel}\ \emph {et~al.}(2025)\citenamefont {Faubel}, \citenamefont {Glenn}, \citenamefont {Jain}, \citenamefont {Gauthier},\ and\ \citenamefont {Glenzer}}]{Faubel2025}%
  \BibitemOpen
  \bibfield  {author} {\bibinfo {author} {\bibfnamefont {S.}~\bibnamefont {Faubel}}, \bibinfo {author} {\bibfnamefont {G.~D.}\ \bibnamefont {Glenn}}, \bibinfo {author} {\bibfnamefont {G.}~\bibnamefont {Jain}}, \bibinfo {author} {\bibfnamefont {M.}~\bibnamefont {Gauthier}},\ and\ \bibinfo {author} {\bibfnamefont {S.~H.}\ \bibnamefont {Glenzer}},\ }\bibfield  {title} {\bibinfo {title} {Replenishing liquid sheet targets to enable high-intensity high-repetition-rate laser--plasma interactions for ion-beam technology},\ }\href {https://doi.org/10.1063/5.0283523} {\bibfield  {journal} {\bibinfo  {journal} {Review of Scientific Instruments}\ }\textbf {\bibinfo {volume} {96}},\ \bibinfo {pages} {093304} (\bibinfo {year} {2025})}\BibitemShut {NoStop}%
\bibitem [{\citenamefont {Popper}\ \emph {et~al.}(2026)\citenamefont {Popper}, \citenamefont {Glenn}, \citenamefont {Jain}, \citenamefont {{R. Halifa Levi}}, \citenamefont {Catabi}, \citenamefont {Elkind}, \citenamefont {Levinson}, \citenamefont {Levanon}, \citenamefont {Glenzer},\ and\ \citenamefont {Pomerantz}}]{Popper2026}%
  \BibitemOpen
  \bibfield  {author} {\bibinfo {author} {\bibfnamefont {N.}~\bibnamefont {Popper}}, \bibinfo {author} {\bibfnamefont {G.~D.}\ \bibnamefont {Glenn}}, \bibinfo {author} {\bibfnamefont {G.}~\bibnamefont {Jain}}, \bibinfo {author} {\bibnamefont {{R. Halifa Levi}}}, \bibinfo {author} {\bibfnamefont {T.}~\bibnamefont {Catabi}}, \bibinfo {author} {\bibfnamefont {M.}~\bibnamefont {Elkind}}, \bibinfo {author} {\bibfnamefont {A.}~\bibnamefont {Levinson}}, \bibinfo {author} {\bibfnamefont {A.}~\bibnamefont {Levanon}}, \bibinfo {author} {\bibfnamefont {S.~H.}\ \bibnamefont {Glenzer}},\ and\ \bibinfo {author} {\bibfnamefont {I.}~\bibnamefont {Pomerantz}},\ }\href {https://doi.org/10.48550/arXiv.2609.33483} {\bibinfo {title} {Continuous {{Laser-Driven}} {$\alpha$} {{Source}}}} (\bibinfo {year} {2026}),\ \Eprint {https://arxiv.org/abs/2609.33483} {arXiv:2609.33483} \BibitemShut {NoStop}%
\bibitem [{\citenamefont {Elkind}\ \emph {et~al.}(2025)\citenamefont {Elkind}, \citenamefont {Popper}, \citenamefont {Cohen}, \citenamefont {Levinson}, \citenamefont {Alaluf}, \citenamefont {Levanon},\ and\ \citenamefont {Pomerantz}}]{Elkind2025}%
  \BibitemOpen
  \bibfield  {author} {\bibinfo {author} {\bibfnamefont {M.}~\bibnamefont {Elkind}}, \bibinfo {author} {\bibfnamefont {N.}~\bibnamefont {Popper}}, \bibinfo {author} {\bibfnamefont {I.}~\bibnamefont {Cohen}}, \bibinfo {author} {\bibfnamefont {A.}~\bibnamefont {Levinson}}, \bibinfo {author} {\bibfnamefont {N.}~\bibnamefont {Alaluf}}, \bibinfo {author} {\bibfnamefont {A.}~\bibnamefont {Levanon}},\ and\ \bibinfo {author} {\bibfnamefont {I.}~\bibnamefont {Pomerantz}},\ }\bibfield  {title} {\bibinfo {title} {Ion acceleration from micrometric targets immersed in an intense laser field},\ }\href {https://doi.org/10.1038/s42005-025-02236-5} {\bibfield  {journal} {\bibinfo  {journal} {Communications Physics}\ }\textbf {\bibinfo {volume} {8}},\ \bibinfo {pages} {315} (\bibinfo {year} {2025})}\BibitemShut {NoStop}%
\bibitem [{\citenamefont {Arber}\ \emph {et~al.}(2015)\citenamefont {Arber}, \citenamefont {Bennett}, \citenamefont {Brady}, \citenamefont {{Lawrence-Douglas}}, \citenamefont {Ramsay}, \citenamefont {Sircombe}, \citenamefont {Gillies}, \citenamefont {Evans}, \citenamefont {Schmitz}, \citenamefont {Bell} \emph {et~al.}}]{Arber2015}%
  \BibitemOpen
  \bibfield  {author} {\bibinfo {author} {\bibfnamefont {T.~D.}\ \bibnamefont {Arber}}, \bibinfo {author} {\bibfnamefont {K.}~\bibnamefont {Bennett}}, \bibinfo {author} {\bibfnamefont {C.~S.}\ \bibnamefont {Brady}}, \bibinfo {author} {\bibfnamefont {A.}~\bibnamefont {{Lawrence-Douglas}}}, \bibinfo {author} {\bibfnamefont {M.~G.}\ \bibnamefont {Ramsay}}, \bibinfo {author} {\bibfnamefont {N.~J.}\ \bibnamefont {Sircombe}}, \bibinfo {author} {\bibfnamefont {P.}~\bibnamefont {Gillies}}, \bibinfo {author} {\bibfnamefont {R.~G.}\ \bibnamefont {Evans}}, \bibinfo {author} {\bibfnamefont {H.}~\bibnamefont {Schmitz}}, \bibinfo {author} {\bibfnamefont {A.~R.}\ \bibnamefont {Bell}}, \emph {et~al.},\ }\bibfield  {title} {\bibinfo {title} {Contemporary particle-in-cell approach to laser-plasma modelling},\ }\href {https://doi.org/10.1088/0741-3335/57/11/113001} {\bibfield  {journal} {\bibinfo  {journal} {Plasma Physics and Controlled Fusion}\ }\textbf {\bibinfo {volume} {57}},\ \bibinfo {pages} {113001} (\bibinfo {year}
  {2015})}\BibitemShut {NoStop}%
\bibitem [{\citenamefont {Tikhonchuk}\ \emph {et~al.}(2005)\citenamefont {Tikhonchuk}, \citenamefont {Andreev}, \citenamefont {Bochkarev},\ and\ \citenamefont {Bychenkov}}]{Tikhonchuk2005}%
  \BibitemOpen
  \bibfield  {author} {\bibinfo {author} {\bibfnamefont {V.~T.}\ \bibnamefont {Tikhonchuk}}, \bibinfo {author} {\bibfnamefont {A.~A.}\ \bibnamefont {Andreev}}, \bibinfo {author} {\bibfnamefont {S.~G.}\ \bibnamefont {Bochkarev}},\ and\ \bibinfo {author} {\bibfnamefont {V.~Y.}\ \bibnamefont {Bychenkov}},\ }\bibfield  {title} {\bibinfo {title} {Ion acceleration in short-laser-pulse interaction with solid foils},\ }\href {https://doi.org/10.1088/0741-3335/47/12B/S69} {\bibfield  {journal} {\bibinfo  {journal} {Plasma Physics and Controlled Fusion}\ }\textbf {\bibinfo {volume} {47}},\ \bibinfo {pages} {B869} (\bibinfo {year} {2005})}\BibitemShut {NoStop}%
\bibitem [{\citenamefont {Bochkarev}\ \emph {et~al.}(2006)\citenamefont {Bochkarev}, \citenamefont {Bychenkov},\ and\ \citenamefont {Tikhonchuk}}]{Bochkarev2006}%
  \BibitemOpen
  \bibfield  {author} {\bibinfo {author} {\bibfnamefont {S.~G.}\ \bibnamefont {Bochkarev}}, \bibinfo {author} {\bibfnamefont {V.~{\relax Yu}.}\ \bibnamefont {Bychenkov}},\ and\ \bibinfo {author} {\bibfnamefont {V.~T.}\ \bibnamefont {Tikhonchuk}},\ }\bibfield  {title} {\bibinfo {title} {Investigation of ion acceleration in an expanding laser plasma by using a hybrid {{Boltzmann-Vlasov-Poisson}} model},\ }\href {https://doi.org/10.1134/S1063780X06030032} {\bibfield  {journal} {\bibinfo  {journal} {Plasma Physics Reports}\ }\textbf {\bibinfo {volume} {32}},\ \bibinfo {pages} {205} (\bibinfo {year} {2006})}\BibitemShut {NoStop}%
\bibitem [{\citenamefont {Haines}\ \emph {et~al.}(2009)\citenamefont {Haines}, \citenamefont {Wei}, \citenamefont {Beg},\ and\ \citenamefont {Stephens}}]{Haines2009}%
  \BibitemOpen
  \bibfield  {author} {\bibinfo {author} {\bibfnamefont {M.~G.}\ \bibnamefont {Haines}}, \bibinfo {author} {\bibfnamefont {M.~S.}\ \bibnamefont {Wei}}, \bibinfo {author} {\bibfnamefont {F.~N.}\ \bibnamefont {Beg}},\ and\ \bibinfo {author} {\bibfnamefont {R.~B.}\ \bibnamefont {Stephens}},\ }\bibfield  {title} {\bibinfo {title} {Hot-{{Electron Temperature}} and {{Laser-Light Absorption}} in {{Fast Ignition}}},\ }\href {https://doi.org/10.1103/PhysRevLett.102.045008} {\bibfield  {journal} {\bibinfo  {journal} {Physical Review Letters}\ }\textbf {\bibinfo {volume} {102}},\ \bibinfo {pages} {045008} (\bibinfo {year} {2009})}\BibitemShut {NoStop}%
\bibitem [{\citenamefont {Mora}(2003)}]{Mora2003}%
  \BibitemOpen
  \bibfield  {author} {\bibinfo {author} {\bibfnamefont {P.}~\bibnamefont {Mora}},\ }\bibfield  {title} {\bibinfo {title} {Plasma {{Expansion}} into a {{Vacuum}}},\ }\href {https://doi.org/10.1103/PhysRevLett.90.185002} {\bibfield  {journal} {\bibinfo  {journal} {Physical Review Letters}\ }\textbf {\bibinfo {volume} {90}},\ \bibinfo {pages} {185002} (\bibinfo {year} {2003})}\BibitemShut {NoStop}%
\bibitem [{\citenamefont {Radier}\ \emph {et~al.}(2022)\citenamefont {Radier}, \citenamefont {Chalus}, \citenamefont {Charbonneau}, \citenamefont {Thambirajah}, \citenamefont {Deschamps}, \citenamefont {David}, \citenamefont {Barbe}, \citenamefont {Etter}, \citenamefont {Matras}, \citenamefont {Ricaud} \emph {et~al.}}]{Radier2022}%
  \BibitemOpen
  \bibfield  {author} {\bibinfo {author} {\bibfnamefont {C.}~\bibnamefont {Radier}}, \bibinfo {author} {\bibfnamefont {O.}~\bibnamefont {Chalus}}, \bibinfo {author} {\bibfnamefont {M.}~\bibnamefont {Charbonneau}}, \bibinfo {author} {\bibfnamefont {S.}~\bibnamefont {Thambirajah}}, \bibinfo {author} {\bibfnamefont {G.}~\bibnamefont {Deschamps}}, \bibinfo {author} {\bibfnamefont {S.}~\bibnamefont {David}}, \bibinfo {author} {\bibfnamefont {J.}~\bibnamefont {Barbe}}, \bibinfo {author} {\bibfnamefont {E.}~\bibnamefont {Etter}}, \bibinfo {author} {\bibfnamefont {G.}~\bibnamefont {Matras}}, \bibinfo {author} {\bibfnamefont {S.}~\bibnamefont {Ricaud}}, \emph {et~al.},\ }\bibfield  {title} {\bibinfo {title} {10 {{PW}} peak power femtosecond laser pulses at {{ELI-NP}}},\ }\href {https://doi.org/10.1017/hpl.2022.11} {\bibfield  {journal} {\bibinfo  {journal} {High Power Laser Science and Engineering}\ }\textbf {\bibinfo {volume} {10}},\ \bibinfo {pages} {e21} (\bibinfo {year} {2022})}\BibitemShut {NoStop}%
\bibitem [{\citenamefont {Li}\ \emph {et~al.}(2022)\citenamefont {Li}, \citenamefont {Qin}, \citenamefont {Zhang}, \citenamefont {Li}, \citenamefont {Fan}, \citenamefont {Wang}, \citenamefont {Xu}, \citenamefont {Wang}, \citenamefont {Yu}, \citenamefont {Xu} \emph {et~al.}}]{Li2022c}%
  \BibitemOpen
  \bibfield  {author} {\bibinfo {author} {\bibfnamefont {A.~X.}\ \bibnamefont {Li}}, \bibinfo {author} {\bibfnamefont {C.~Y.}\ \bibnamefont {Qin}}, \bibinfo {author} {\bibfnamefont {H.}~\bibnamefont {Zhang}}, \bibinfo {author} {\bibfnamefont {S.}~\bibnamefont {Li}}, \bibinfo {author} {\bibfnamefont {L.~L.}\ \bibnamefont {Fan}}, \bibinfo {author} {\bibfnamefont {Q.~S.}\ \bibnamefont {Wang}}, \bibinfo {author} {\bibfnamefont {T.~J.}\ \bibnamefont {Xu}}, \bibinfo {author} {\bibfnamefont {N.~W.}\ \bibnamefont {Wang}}, \bibinfo {author} {\bibfnamefont {L.~H.}\ \bibnamefont {Yu}}, \bibinfo {author} {\bibfnamefont {Y.}~\bibnamefont {Xu}}, \emph {et~al.},\ }\bibfield  {title} {\bibinfo {title} {Acceleration of 60 {{MeV}} proton beams in the commissioning experiment of the {{SULF-10 PW}} laser},\ }\href {https://doi.org/10.1017/hpl.2022.17} {\bibfield  {journal} {\bibinfo  {journal} {High Power Laser Science and Engineering}\ }\textbf {\bibinfo {volume} {10}},\ \bibinfo {pages} {e26} (\bibinfo {year}
  {2022})}\BibitemShut {NoStop}%
\bibitem [{\citenamefont {Yao}\ \emph {et~al.}(2025)\citenamefont {Yao}, \citenamefont {Leli{\`e}vre}, \citenamefont {Cohen}, \citenamefont {Waltenspiel}, \citenamefont {Allaoua}, \citenamefont {Antici}, \citenamefont {Ayoul}, \citenamefont {Beck}, \citenamefont {Beluze}, \citenamefont {Blancard} \emph {et~al.}}]{Yao2025}%
  \BibitemOpen
  \bibfield  {author} {\bibinfo {author} {\bibfnamefont {W.}~\bibnamefont {Yao}}, \bibinfo {author} {\bibfnamefont {R.}~\bibnamefont {Leli{\`e}vre}}, \bibinfo {author} {\bibfnamefont {I.}~\bibnamefont {Cohen}}, \bibinfo {author} {\bibfnamefont {T.}~\bibnamefont {Waltenspiel}}, \bibinfo {author} {\bibfnamefont {A.}~\bibnamefont {Allaoua}}, \bibinfo {author} {\bibfnamefont {P.}~\bibnamefont {Antici}}, \bibinfo {author} {\bibfnamefont {Y.}~\bibnamefont {Ayoul}}, \bibinfo {author} {\bibfnamefont {A.}~\bibnamefont {Beck}}, \bibinfo {author} {\bibfnamefont {A.}~\bibnamefont {Beluze}}, \bibinfo {author} {\bibfnamefont {C.}~\bibnamefont {Blancard}}, \emph {et~al.},\ }\bibfield  {title} {\bibinfo {title} {Characterization and performance of the {{Apollon}} main short-pulse laser beam following its commissioning at 2 {{PW}} level},\ }\href {https://doi.org/10.1063/5.0252874} {\bibfield  {journal} {\bibinfo  {journal} {Physics of Plasmas}\ }\textbf {\bibinfo {volume} {32}},\ \bibinfo {pages} {043106} (\bibinfo {year}
  {2025})}\BibitemShut {NoStop}%
\bibitem [{\citenamefont {Weiner}(2009)}]{Weiner2009}%
  \BibitemOpen
  \bibfield  {author} {\bibinfo {author} {\bibfnamefont {A.}~\bibnamefont {Weiner}},\ }\href {https://doi.org/10.1002/9780470473467} {\emph {\bibinfo {title} {Ultrafast {{Optics}}}}}\ (\bibinfo  {publisher} {John Wiley \& Sons, Ltd.},\ \bibinfo {address} {Hoboken, New Jersey},\ \bibinfo {year} {2009})\BibitemShut {NoStop}%
\bibitem [{\citenamefont {Gibbon}(2005)}]{Gibbon2005}%
  \BibitemOpen
  \bibfield  {author} {\bibinfo {author} {\bibfnamefont {P.}~\bibnamefont {Gibbon}},\ }\href {https://doi.org/10.1142/p116} {\emph {\bibinfo {title} {Short {{Pulse Laser Interactions}} with {{Matter}}}}}\ (\bibinfo  {publisher} {Imperial College Press},\ \bibinfo {address} {London, England},\ \bibinfo {year} {2005})\BibitemShut {NoStop}%
\end{thebibliography}%

\newpage
\section*{End Matter}
\textit{Appendix A: Laser, Target, and Diagnostic Parameters:} The NePTUN laser produced pulses containing up to 300~mJ on target in a best-compressed pulse duration of 25~fs as measured with an autocorrelator after the laser compressor. This measurement was performed prior to any experimental modifications to the laser spectral phase. The laser front end is based on ps OPCPA, providing excellent intrinsic pulse contrast: as described in Ref.~\cite{Porat2019}, the contrast is approximately $10^{-11}$ more than 60~ps before the peak of the pulse, and better than $10^{-8}$ more than 5~ps before the peak of the pulse. The laser was focused onto the target at normal incidence with an f/2.5 off-axis parabola. The focal spot intensity profile was measured using a 100x infinity-corrected objective (Mitutoyo Plan Apo SL100) and in-vacuum CCD camera (Imaging Source DMK 27BUR0135) at low laser power, then scaled using the total pulse energy, pulse duration, and camera pixel area to obtain an estimated peak intensity on target of $6\times10^{19}$~W/cm\textsuperscript{2}. The focal spot size used in the PIC simulations (Appendix B) was scaled to match this intensity using the modeled pulse energy and pulse duration.

Before beginning the experimental scan over $D_{3}$, the proton signal observed on the Thomson parabola was qualitatively maximized by adjusting $D_{2}$. The optimum was observed at $D_{2}=100$~fs\textsuperscript{2}, a modest perturbation that calculations using the measured laser spectrum indicate broadened the pulse to a FWHM of 26.4~fs. This value was held constant for the rest of the experiment.

The liquid H\textsubscript{2}O sheet jet was generated by pumping HPLC-grade neat water through a Micro 1 glass microfluidic nozzle (Micronit) using an HPLC pump (Shimadzu LC-40D). The sheet thickness decreases with distance from the nozzle aperture according to a well-characterized scaling relation \cite{Crissman2022}. The laser was focused onto the jet \qty{2}{\milli\meter} from the nozzle, implying that the target was \qty{380}{\nano\meter} thick at the interaction point. The jet was intercepted \qty{4}{\milli\meter} below the interaction by a heated Cu catcher with an \diameter\qty{800}{\micro\meter} orifice. Water was evacuated from the catcher interior using both gravity and vapor pressure and returned to the primary sample reservoir using a closed-loop recirculation system \cite{Hoffman2022a}. A LN\textsubscript{2} cold finger captured water vapor that evaporated from the jet surface while it was exposed to the chamber vacuum environment. During jet operation the target chamber maintained a typical pressure of approximately $5\times10^{-4}$~\unit{\milli\bar}.

The energy spectra of the accelerated protons were measured by a differentially pumped Thomson parabola ion spectrometer (TP). The TP collected ions along the nominal target rear-surface normal direction within a solid angle of $1.2\times10^{-6}$~sr. Ions were detected using a CsI(Tl) scintillator imaged by an sCMOS scientific camera (Zyla 5.5, Andor). The scintillation emission from CsI(Tl) decays on \unit{\micro\second} timescales, ensuring that each camera image corresponds to a single laser shot.

\textit{Appendix B: PIC Simulations:}
The laser pulses in the PIC simulations were initialized with a total energy of $300~\mathrm{mJ}$. The laser had a focal spot size of $w_0=4.5$~\unit{\micro\meter} and a center wavelength of $\lambda=800~\mathrm{nm}$. For $D_{3}=0$~fs\textsuperscript{3}, the FWHM of the calculated pulse profile was 26.5~fs and the peak intensity was $6\times10^{19}~\mathrm{W/cm^2}$. Simulated laser temporal intensity profiles were reconstructed from the measured laser spectrum according to the procedure described in Appendix C below.

The initial density profile was uniform within an H$_2$O target of thickness \qty{0.38}{\micro\meter} in the $x$ direction and transverse dimensions of $32\times32$~\unit{\micro\meter\squared} in the $y$ and $z$ directions. 
The simulations used open boundary conditions in all directions, and the transverse target dimensions were less than the simulation domain dimensions ($40\times40$~\unit{\micro\meter\squared}) to mitigate edge effects. The target was surrounded along all axes by an exponential density gradient with a small scale length of $\lambda/60$. We used 16 electron, 8 proton, and 8 oxygen ion macroparticles per cell. 

\textit{Appendix C: Laser Temporal Intensity Profile:}
The laser temporal intensity profiles used in the PIC and Lagrangian simulations were computed numerically from the measured laser spectrum and specified spectral phase values, assuming a flat initial phase, as follows. The time-domain complex envelope of an ultrashort pulse is related to the spectral components by \cite{Weiner2009}

\begin{align}
E(t)=\frac{1}{2\pi}\int\mathrm{d}\Omega\,\tilde{E}(\Omega)\,\mathrm{e}^{i\Omega t}\mathrm{e}^{-i\psi(\Omega)}\,,
\end{align}
where $\Omega=\omega-\omega_{0}$, $\psi(\Omega)$ is the spectral phase, and the carrier frequency is $\omega_{0}$. The spectral phase is commonly given in terms of a Taylor expansion about the carrier frequency, $\psi(\Omega)=\psi_{0}+\frac{\partial\psi}{\partial\Omega}\Omega+\frac{1}{2}\frac{\partial^{2}\psi}{\partial\Omega^{2}}\Omega^{2}+\frac{1}{6}\frac{\partial^{3}\psi}{\partial\Omega^{3}}\Omega^{3}+\cdots$, with all derivatives evaluated at $\Omega=0$. In our earlier notation $D_{2}=\frac{\partial^{2}\psi}{\partial\Omega^{2}}$ and $D_{3}=\frac{\partial^{3}\psi}{\partial\Omega^{3}}$. As before, the group delay is $+\frac{\partial\psi}{\partial\Omega}$ such that positive $D_{3}$ produces post-pulses.

To numerically obtain the temporal intensity envelope, we begin with the measured time-integrated laser spectrum, $I(\omega)$. The centroid of the spectrum is used to compute the carrier frequency, and we compute the spectral field amplitude as $\tilde{E}(\Omega)=\sqrt{I(\Omega)}$. The specified dispersion is $\psi=\frac{1}{2}D_{2}\Omega^{2}+\frac{1}{6}D_{3}\Omega^{3}$, where we have neglected the zero- and first-order terms because they only modify the overall phase and pulse arrival time. We apply the dispersion by multiplying the spectral field amplitude $\tilde{E}(\Omega)$ by $\exp(-i\psi(\Omega))$. We then perform an inverse discrete Fourier transform to obtain the complex envelope $E(t)$ and compute the temporal intensity profile as $I(t)=\left|E(t)\right|^{2}$. To compute $a_{0}(t)$, the temporal intensity profile is scaled by the measured total pulse energy and focal spot area to produce a temporal profile in W/cm\textsuperscript{2}. Finally, we compute $a_{0}(t)$ using the relation $a_{0}(t)=0.855\times10^{-9}\sqrt{I(t)\,[\text{W}/\text{cm}^{2}]}\,\lambda\,$[\unit{\micro\meter}] \cite{Gibbon2005}.

\end{document}